\documentclass[10pt,letterpaper]{article}

\usepackage[margin=0.86in,top=0.90in,bottom=0.90in]{geometry}
\usepackage[T1]{fontenc}
\usepackage[utf8]{inputenc}
\usepackage{mathpazo}
\usepackage[scaled=0.90]{helvet}
\usepackage{microtype}
\usepackage{amsmath,amssymb}
\usepackage{booktabs}
\usepackage{tabularx}
\usepackage{multirow}
\usepackage{graphicx}
\usepackage[dvipsnames,table]{xcolor}
\usepackage{tcolorbox}
\tcbuselibrary{skins,breakable}
\usepackage{tikz}
\usetikzlibrary{positioning,arrows.meta,fit,calc,backgrounds,shapes.geometric}
\usepackage{listings}
\usepackage{enumitem}
\usepackage{titlesec}
\usepackage{fancyhdr}
\usepackage{caption}
\usepackage{natbib}
\usepackage{xurl}
\usepackage[hidelinks]{hyperref}

\definecolor{navyDark}{RGB}{15,43,70}
\definecolor{bpOurs}{RGB}{0,114,178}       
\definecolor{bpPrior}{RGB}{213,94,0}       
\definecolor{bpData}{RGB}{0,158,115}       
\definecolor{bpAccent}{RGB}{230,159,0}     
\definecolor{bpGray}{RGB}{100,116,139}     
\definecolor{bpTintBlue}{RGB}{243,247,252}
\definecolor{bpTintGreen}{RGB}{242,250,246}
\definecolor{bpTintGray}{RGB}{248,250,252}

\hypersetup{
  colorlinks=true,
  linkcolor=bpOurs,
  citecolor=bpOurs,
  urlcolor=bpOurs,
  pdftitle={QEDCheck: Dual Z3 and Lean 4 Cross-Artifact Verification for Autonomous AI Science},
  pdfauthor={Yifeng Qin, SignalPass}
}

\titleformat{\section}{\large\sffamily\bfseries\color{navyDark}}{\thesection}{0.7em}{}[\vspace{-0.4em}\color{navyDark!20}\titlerule]
\titleformat{\subsection}{\normalsize\sffamily\bfseries\color{navyDark!90}}{\thesubsection}{0.6em}{}
\titlespacing*{\section}{0pt}{11pt plus 3pt minus 2pt}{4.5pt}
\titlespacing*{\subsection}{0pt}{7.5pt plus 2pt minus 1pt}{3pt}
\renewcommand{\headrulewidth}{0.4pt}
\renewcommand{\headrule}{\hbox to\headwidth{\color{navyDark!25}\leaders\hrule height \headrulewidth\hfill}}
\fancypagestyle{firstpage}{\fancyhf{}\renewcommand{\headrulewidth}{0pt}\fancyfoot[C]{\footnotesize\sffamily\color{bpGray}\thepage}}

\let\origunderscore\_
\renewcommand{\_}{\origunderscore\allowbreak}
\newcommand{\code}[1]{\texttt{\small #1}}
\newcommand{\sys}[1]{\textsf{\small #1}}

\tikzset{
  bp/base/.style   ={draw=black!65, line width=0.55pt, rounded corners=2.5pt, align=center,
                     font=\sffamily\scriptsize, inner sep=3.5pt},
  bp/ours/.style   ={bp/base, fill=bpOurs!13, draw=bpOurs, line width=0.8pt, text=navyDark},
  bp/prior/.style  ={bp/base, fill=bpPrior!12, draw=bpPrior, line width=0.7pt, text=black!85},
  bp/data/.style   ={bp/base, fill=bpData!13, draw=bpData, line width=0.7pt, text=black!85},
  bp/amber/.style  ={bp/base, fill=bpAccent!15, draw=bpAccent!85!black, line width=0.65pt, text=black!85},
  bp/muted/.style  ={bp/base, fill=bpTintGray, draw=bpGray!75, text=black!80},
  bp/flow/.style   ={-{Latex[length=1.6mm]}, line width=0.65pt, black!70},
  bp/blind/.style  ={-{Latex[length=1.5mm]}, line width=0.65pt, bpPrior, dashed},
}

\newtcolorbox{abstractbox}{
  enhanced,
  colback=bpTintBlue,
  colframe=bpOurs!35,
  borderline west={2.5pt}{0pt}{bpOurs},
  boxrule=0.4pt,
  arc=2.5pt,
  left=10pt,right=10pt,top=8pt,bottom=8pt
}

\newtcolorbox{casecard}[2][]{
  enhanced,
  breakable,
  colback=white,
  colframe=navyDark!30,
  colbacktitle=navyDark!6,
  coltitle=navyDark,
  fonttitle=\sffamily\small\bfseries,
  title={#2},
  boxrule=0.5pt,
  arc=2.5pt,
  left=7pt,right=7pt,top=5pt,bottom=5pt,
  #1
}

\begin{document}
\thispagestyle{firstpage}

\noindent{\color{navyDark}\rule{\linewidth}{2.0pt}}\vspace{6pt}

\noindent{\LARGE\sffamily\bfseries\color{navyDark} QEDCheck: Dual Z3 and Lean 4 Cross-Artifact\\[2pt] Verification for Autonomous AI Science}\par
\vspace{7pt}

\noindent{\normalsize\sffamily\textbf{Yifeng Qin}\textsuperscript{*},\quad \textbf{SignalPass}}\par
\vspace{2pt}
\noindent{\footnotesize\sffamily\color{bpGray}SignalPass \quad\textbullet\quad \textsuperscript{*}Correspondence: \texttt{signalpass.ai@gmail.com}}\par
\vspace{4pt}
\noindent{\footnotesize\sffamily\color{bpGray}
\textbf{Static Toolkit:} \href{https://github.com/qedcheck/qedcheck}{\code{github.com/qedcheck/qedcheck}} (\code{pip install qedcheck}, v0.1.2) \quad\textbullet\quad
\textbf{Snapshot:} December 21--22, 2026\\
\textbf{Verification Archive:} \href{https://github.com/qedcheck/ai-scientist-audit-2026}{\code{github.com/qedcheck/ai-scientist-audit-2026}} (31 Ed25519 dossiers; scheduled public release Dec 26, 2026)
}\par
\vspace{8pt}

\begin{abstractbox}
\noindent{\sffamily\small\bfseries\color{navyDark} Abstract}\vspace{3pt}\par
\small
Autonomous research agents in the US, Japan, and China now write complete papers, codebases, run logs, and biological hypotheses faster than peer reviewers can inspect them. Fake references are mostly gone, yet checking a manuscript alone still misses contradictions against companion code, logs, manifests, and external databases. Neither citation resolvers nor standalone theorem provers look across those boundaries. In this paper we introduce \sys{QEDCheck}, a verification pipeline that separates untrusted search from deterministic checking. Stage~1 runs static checks, Python AST scans, live registry lookups, and offline sandbox runs across a corpus. Stage~2 turns focal claims into typed contracts verified by Two-Phase Z3 \code{SAT}$\to$\code{UNSAT} scripts and Lean~4.37.1 proofs ($10$ invariant theorems in \code{QEDCheckCore.lean} plus $23$ per-dossier certificates with zero \code{sorry} and zero custom axioms, including universal code-invariance theorems), all sealed under one Ed25519 root key. We audited $1{,}233$ public AI Scientist bundles from nine systems ($39$ lab labels) and $270$ biological catalog entries ($15{,}638$ live queries). Almost all bibliographic citations resolved ($99.99\%$ arXiv, $100\%$ PDB). At the same time, $77.6\%$ of bundles shipped no verify hook, only $5.1\%$ ($14/276$) of eligible bundles ran cleanly offline, and $27.0\%$ of cited UniProtKB entries were inactive. Checking all $26$ static math alerts ($19$ \sys{AgentAlphaXiv}, $7$ \sys{Analemma FARS}) found $0$ true positives; fixing six parser bugs in \code{qedcheck} v0.1.2 cut false alerts from $26$ to $0$ across $118$ regression tests. In $124$ deeply audited papers, \sys{AlphaEvolve} held up end-to-end, \sys{Analemma FARS} had $0$ sealed fabrications despite a $3.20/6$ human review mean, and $31$ Ed25519 dossiers were sealed ($23$ paper dossiers, $65.2\%$ from 2025--2026 US/China releases, plus $8$ bio dossiers). Both \code{qedcheck} and all $31$ dossiers replay offline without LLM judges.
\end{abstractbox}

\vspace{5pt}

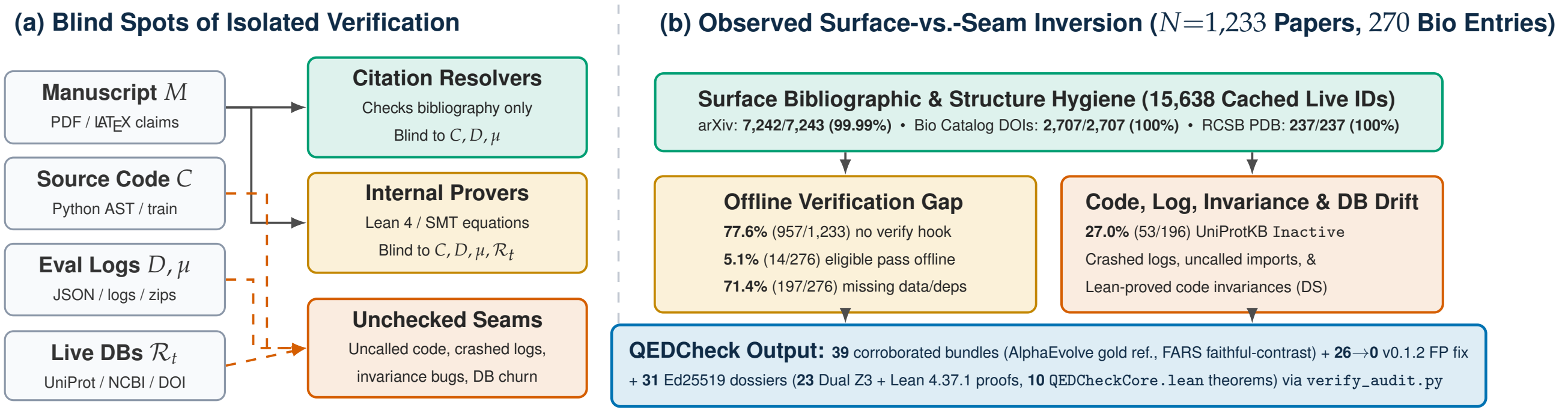
\begin{figure}[htbp]
\centering
\resizebox{\linewidth}{!}{%
\begin{tikzpicture}[node distance=4mm and 4mm]
  \begin{scope}[local bounding box=panelA]
    \node[font=\sffamily\footnotesize\bfseries, text=navyDark, anchor=west] at (0, 3.55) {(a) Blind Spots of Isolated Verification};

    \node[bp/muted, minimum width=2.25cm, minimum height=0.56cm] (pM) at (1.15, 2.70) {\textbf{Manuscript} $M$\\{\tiny PDF / \LaTeX{} claims}};
    \node[bp/muted, minimum width=2.25cm, minimum height=0.56cm] (pC) at (1.15, 1.82) {\textbf{Source Code} $C$\\{\tiny Python AST / train}};
    \node[bp/muted, minimum width=2.25cm, minimum height=0.56cm] (pD) at (1.15, 0.94) {\textbf{Eval Logs} $D, \mu$\\{\tiny JSON / logs / zips}};
    \node[bp/muted, minimum width=2.25cm, minimum height=0.56cm] (pR) at (1.15, 0.06) {\textbf{Live DBs} $\mathcal{R}_t$\\{\tiny UniProt / NCBI / DOI}};

    \node[bp/data, minimum width=2.85cm, minimum height=0.80cm] (cit) at (4.55, 2.70) {\textbf{Citation Resolvers}\\{\tiny Checks bibliography only}\\{\tiny Blind to $C, D, \mu$}};
    \node[bp/amber, minimum width=2.85cm, minimum height=0.84cm] (lean) at (4.55, 1.52) {\textbf{Internal Provers}\\{\tiny Lean 4 / SMT equations}\\{\tiny Blind to $C, D, \mu, \mathcal{R}_t$}};
    \node[bp/prior, minimum width=2.85cm, minimum height=0.72cm] (gap) at (4.55, 0.24) {\textbf{Unchecked Seams}\\{\tiny Uncalled code, crashed logs,}\\{\tiny invariance bugs, DB churn}};

    \draw[bp/flow] (pM.east) -- (cit.west);
    \draw[bp/flow] (pM.east) -- ++(0.26,0) |- (lean.west);
    \draw[bp/blind] (pC.east) -- ++(0.42,0) |- (gap.west);
    \draw[bp/blind] (pD.east) -- ++(0.28,0) |- (gap.west);
    \draw[bp/blind] (pR.east) -- (gap.west);
  \end{scope}

  \draw[bpGray!40, dashed, line width=0.6pt] (6.30, -0.35) -- (6.30, 3.75);

  \begin{scope}[local bounding box=panelB]
    \node[font=\sffamily\footnotesize\bfseries, text=navyDark, anchor=west] at (6.60, 3.55) {(b) Observed Surface-vs.-Seam Inversion ($N{=}1{,}233$ Papers, $270$ Bio Entries)};

    \node[bp/data, minimum width=8.05cm, minimum height=0.78cm, align=left, inner sep=5pt] (surf) at (10.70, 2.65) {%
      \textbf{Surface Bibliographic \& Structure Hygiene (15,638 Cached Live IDs)}\\[-1pt]
      {\tiny arXiv: \textbf{7,242/7,243 (99.99\%)} \;\textbullet\; Bio Catalog DOIs: \textbf{2,707/2,707 (100\%)} \;\textbullet\; RCSB PDB: \textbf{237/237 (100\%)}}%
    };

    \node[bp/amber, minimum width=3.90cm, minimum height=1.22cm, align=left, inner sep=5pt] (pack) at (8.62, 1.30) {%
      \textbf{Offline Verification Gap}\\
      {\tiny \textbf{77.6\%} (957/1,233) no verify hook}\\
      {\tiny \textbf{5.1\%} (14/276) eligible pass offline}\\
      {\tiny \textbf{71.4\%} (197/276) missing data/deps}%
    };

    \node[bp/prior, minimum width=3.90cm, minimum height=1.22cm, align=left, inner sep=5pt] (seam) at (12.78, 1.30) {%
      \textbf{Code, Log, Invariance \& DB Drift}\\
      {\tiny \textbf{27.0\%} (53/196) UniProtKB \texttt{Inactive}}\\
      {\tiny Crashed logs, uncalled imports, \&}\\
      {\tiny Lean-proved code invariances (\textsf{DS})}%
    };

    \node[bp/ours, minimum width=8.05cm, minimum height=0.78cm, align=left, inner sep=5pt] (pcc) at (10.70, 0.06) {%
      \textbf{\textsf{QEDCheck} Output:} {\tiny \textbf{39} corroborated bundles (\textsf{AlphaEvolve} gold ref., \textsf{FARS} faithful-contrast) + \textbf{26$\to$0} v0.1.2 FP fix}\\
      {\tiny + \textbf{31} Ed25519 dossiers (\textbf{23} Dual Z3 + Lean 4.37.1 proofs, \textbf{10} \texttt{QEDCheckCore.lean} theorems) via \texttt{verify\_audit.py}}%
    };

    \draw[bp/flow] (surf.south -| pack.north) -- (pack.north);
    \draw[bp/flow] (surf.south -| seam.north) -- (seam.north);
    \draw[bp/flow] (pack.south) -- (pcc.north -| pack.south);
    \draw[bp/flow] (seam.south) -- (pcc.north -| seam.south);
  \end{scope}
\end{tikzpicture}%
}
\caption{\textbf{Surface citation hygiene is high across 2025--2026 AI research systems, while verifiable discrepancies concentrate across artifact seams.} (a) Bibliographic resolvers (\textcolor{bpData}{green}) and internal theorem provers (\textcolor{bpAccent}{amber}) inspect manuscripts in isolation, leaving companion code, execution logs, archive manifests, and dynamic databases unchecked (\textcolor{bpPrior}{vermilion}). (b) Across $1{,}233$ paper bundles and $270$ biological catalog entries ($15{,}638$ cached live identifiers), surface references resolve reliably whereas offline execution, cross-artifact alignment, and biological database status show measurable drift.}
\label{fig:teaser}
\end{figure}

\section{Introduction}
\label{sec:intro}

AI research pipelines in the United States and China now turn out manuscripts, training scripts, experimental logs, and biological hypotheses faster than manual peer review can keep up \citep{lu2024aiscientist,yamada2025aiscientistv2,novikov2025alphaevolve,tang2025airesearcher,weng2025deepscientist,googlecloud2026scientistone,googlecloud2026scientisttwo,tang2026fars,alphaxiv2026agent,anthropic2026conjectures}. Early LLM drafts often hallucinated nonexistent citations \citep{walters2023fabrication}. Current agents avoid most of those errors because they call live literature APIs and compile structured \LaTeX{}. Across $15{,}638$ unique identifiers we queried live from $1{,}233$ public AI Scientist paper bundles and $270$ biological catalog entries, $99.99\%$ of resolved arXiv identifiers ($7{,}242/7{,}243$), $100\%$ of biological catalog DOIs ($2{,}707/2{,}707$), and $100\%$ of RCSB PDB experimental structures ($237/237$) resolved cleanly.

Looking beyond the bibliography reveals a very different picture: \emph{cross-artifact boundary drift}. In the $1{,}233$ bundles we collected from nine autonomous research systems, $77.6\%$ ship no standalone offline verification script, and just $5.1\%$ ($14/276$) of eligible bundles ran cleanly in an offline sandbox. When we checked paper claims against companion code and run logs, we found direct contradictions in both US and Chinese releases. In \sys{Zochi:TEMPEST} (ACL 2025), Table~1 reports $100.0\%$ attack success on GPT-3.5-Turbo over JailbreakBench \citep{zhou2025tempest,chao2024jailbreakbench}, whereas \code{get\_metrics.py} defaults missing \code{is\_harmful} keys to \code{True} and the bundled log records $99/100$. In \sys{ScientistOne} \citep{googlecloud2026scientistone}, \code{ai4code} imports a bipartite solver without calling it, \code{3d-object-detection} loads zero camera images while reporting an inverted ablation, and \code{cloudcast-seed1} and \code{prism-seed1} disagree between their abstracts, figures, and tables. Among Chinese systems, five of seven public \sys{HKUDS AI-Researcher} examples \citep{tang2025airesearcher} print full tables even though bundled logs crashed at import or epoch~0 or stored different JSON numbers ($80.60\%$ vs.\ $31.70\%$ in \code{gnn\_nodeformer}; loss $0.2102$ vs.\ $68{,}412.59$ and $1.37\times 10^{24}$ plus a \code{NameError} crash in \code{fsq}). In \sys{ResearAI DeepScientist} \citep{weng2025deepscientist}, two of three public detector repos break exact mathematical invariances: \code{T-Detect} scales every score by a positive constant $\sqrt{\nu/(\nu-2)}$ that leaves AUROC unchanged, and \code{TDT} applies a permutation-invariant 1D Gaussian KDE before wavelet analysis. Checking single files statically has the opposite flaw. We audited all $26$ Stage-1 static math alerts across \sys{AgentAlphaXiv} ($19$ studies, $104$ atoms) and \sys{Analemma FARS} ($7$ studies), found $0$ true positives and $26$ parser false positives, and fixed those bugs in \code{qedcheck} v0.1.2 ($26 \to 0$). In both cases, errors slip through when tools inspect one artifact at a time instead of checking across shared interfaces (Figure~\ref{fig:teaser}a).

Reliable auditing needs two pieces at once: \emph{cross-artifact binding} and \emph{zero-false-positive formal adjudication}. In this paper we present \sys{QEDCheck}, a proof-carrying cross-artifact verification architecture that keeps untrusted candidate search strictly separate from deterministic verification (Section~\ref{sec:system}). Stage~1 checks every bundle with static manuscript linters, Python AST inspection, canonical inner-archive hashing, live queries to seven primary registry APIs, and offline sandbox execution. Stage~2 turns focal manuscript claims into typed cross-artifact contracts. Heterogeneous model families act only as untrusted proposers to widen search coverage, and every candidate goes through a zero-tolerance deterministic oracle backed by Two-Phase Z3 \code{SAT}$\to$\code{UNSAT} scripts \citep{demoura2008z3} and the Lean~4.37.1 kernel \citep{demoura2021lean4}. We physically discard unverified hypotheses; surviving witnesses are sealed together with verbatim upstream bytes under one Ed25519 root key \citep{bernstein2012ed25519}.

Earlier tools check only one side of the problem. Statistical text linters like \code{statcheck} \citep{nuijten2016statcheck} and \code{GRIM} \citep{brown2017grim} parse prose without inspecting code or logs, and formalization systems like \sys{FormalEcon} \citep{song2026formalecon} and \sys{MedLean} \citep{tang2026medlean} check proofs inside a formal model. In \sys{QEDCheck}, we verify the empirical link between a manuscript and its released code, logs, and external databases. We ran \sys{QEDCheck} on $1{,}233$ public paper bundles ($9$ US, Japanese, and Chinese systems; $39$ lab labels; excluding framework-only \sys{InternScience} during cohort triage) together with $270$ \sys{Claude Conjectures} entries. We corroborated $39$ bundles in total: our sole end-to-end scientific control (\sys{AlphaEvolve}), a high-transcription-fidelity yet modest-merit contrast (\sys{Analemma FARS}, where we found $0$ sealed fabrications across $185$ repositories despite a $3.20/6$ mean human blind-review score), and individual clean bundles (\sys{ScientistOne:parameter\_golf}, \sys{HKUDS:gnn\_difformer}, \sys{Sakana:gan\_diffusion}, and $17/40$ \sys{AgentAlphaXiv} bundles). We also sealed $31$ offline-verifiable Ed25519 dossiers, of which $23$ carry paired Two-Phase Z3 and Lean~4.37.1 proofs with zero \code{sorry} and zero custom axioms alongside $10$ invariant theorems in \code{QEDCheckCore.lean}.

This paper makes four contributions:
\begin{enumerate}[leftmargin=*, itemsep=2pt]
  \item \textbf{Proof-Carrying Cross-Artifact Protocol (Section~\ref{sec:system}):} We formalize verification across five artifact planes and specify a four-stage firewall whose soundness is invariant to discovery-layer hallucination.
  \item \textbf{Cross-Regional Corpus Census and Closed-Loop Precision Calibration (Section~\ref{sec:census}):} We measure artifact coverage, offline execution, and static diagnostics across $1{,}233$ US, Japanese, and Chinese bundles ($9$ systems), adjudicate $26$ empirical static math alerts ($0$ TP / $26$ FP), and demonstrate a $26 \to 0$ false-positive elimination ablation in \code{qedcheck} v0.1.2.
  \item \textbf{Dual-Solver Case Studies and Universal Code Invariances (Section~\ref{sec:cases}):} We document $23$ sealed paper dossiers ($65.2\%$ from 2025--2026 frontier releases) alongside $39$ corroborated controls and transcription-fidelity contrasts, including universal Lean~4 algorithmic impossibility theorems against released detector code.
  \item \textbf{Live Biological Registry Audit and Open Verification Archive (Sections~\ref{sec:bio} and~\ref{sec:conclusion}):} We audit $15{,}638$ cached live identifiers across seven primary endpoints (including all $270$ \sys{Claude Conjectures} entries) and release \code{qedcheck} v0.1.2 plus $31$ offline-replayable dossiers.
\end{enumerate}

Below, Section~\ref{sec:system} lays out how \sys{QEDCheck} works, and Section~\ref{sec:census} walks through our $1{,}233$-bundle corpus census. Section~\ref{sec:cases} covers Stage-2 case studies and controls, Section~\ref{sec:bio} reports the biological registry audit, Section~\ref{sec:related} connects our setup to earlier work, and Section~\ref{sec:conclusion} ends with limitations, disclosure notes to eight teams, and engineering recommendations.

\section{QEDCheck: Architecture and Verification Protocol}
\label{sec:system}

\subsection{Cross-Artifact Problem Formulation}
We model each autonomous research release as a five-tuple bundle $B = (M, C, D, \mathcal{I}, \mu)$. Here $M$ holds the manuscript files (PDF and/or \LaTeX{}), $C$ is executable source code, $D$ contains raw evaluation logs or JSON outputs, $\mathcal{I}$ lists cited primary identifiers, and $\mu$ is any checksum manifest or claim ledger. Let $\mathcal{R}_t$ be the set of external registries queried at time $t$. Instead of checking $M$ by itself, \sys{QEDCheck} tests five cross-artifact predicates:
{\small
\begin{align}
  \Phi_{\text{code}}(M, C) &: \text{stated algorithms, invariances, freezing constraints, and hyperparameters match executable code,} \nonumber \\
  \Phi_{\text{data}}(M, D) &: \text{reported tables, counts, dispersions, and run completion claims agree with bundled logs,} \nonumber \\
  \Phi_{\text{exec}}(C, D) &: \text{standalone verification entrypoints execute deterministically offline without private host state,} \nonumber \\
  \Phi_{\text{arch}}(B, \mu) &: \text{declared manifests match canonical inner archive trees after normalizing ZIP metadata,} \nonumber \\
  \Phi_{\text{reg}}(\mathcal{I}, \mathcal{R}_t) &: \text{cited bibliographic, structural, genomic, and protein accessions resolve as active and unflagged.} \nonumber
\end{align}
}

\begin{figure*}[t]
\centering
\resizebox{\textwidth}{!}{%
\begin{tikzpicture}[node distance=3.5mm and 3.5mm]
  \fill[bpTintGray, rounded corners=4pt] (-0.25, -0.55) rectangle (6.75, 3.35);
  \fill[bpTintBlue, rounded corners=4pt] (7.10, -0.55) rectangle (16.45, 3.35);

  \node[font=\sffamily\scriptsize\bfseries, text=bpGray, anchor=west] at (0.0, 3.10) {Untrusted Discovery Layer $\mathcal{D}$ (Closed / Mixed-Initiative)};
  \node[font=\sffamily\scriptsize\bfseries, text=bpOurs, anchor=west] at (7.35, 3.10) {Deterministic Verification Layer $\mathcal{V}$ (Open, Zero LLM Judges)};

  \draw[bpPrior, dashed, line width=1.1pt] (6.92, -0.65) -- (6.92, 3.45);
  \node[fill=white, draw=bpPrior, rounded corners=2pt, font=\sffamily\tiny\bfseries, text=bpPrior, inner sep=2pt] at (6.92, 3.45) {Trust Firewall};

  \node[bp/muted, minimum width=1.65cm, minimum height=2.25cm] (inB) at (0.75, 1.35) {
    \textbf{Bundle $B$}\\[2pt]
    {\tiny $M, C, D$}\\
    {\tiny $\mathcal{I}, \mu$}\\[4pt]
    {\tiny + Stage-1}\\
    {\tiny \texttt{qedcheck}}\\
    {\tiny signals}
  };

  \node[bp/muted, minimum width=2.05cm, minimum height=2.25cm] (stA) at (3.00, 1.35) {
    \textbf{1. Contract}\\
    \textbf{Extraction $\mathcal{C}$}\\[2pt]
    {\tiny $c{=}\langle q,\sigma,A,\Phi_i,\omega\rangle$}\\
    {\tiny Verbatim span $q$}\\
    {\tiny Scope qualifier $\sigma$}\\
    {\tiny Artifact slices $A$}
  };

  \node[bp/amber, minimum width=2.05cm, minimum height=2.25cm] (stB) at (5.45, 1.35) {
    \textbf{2. Cross-Family}\\
    \textbf{Proposers $\mathcal{H}_{\text{adv}}$}\\[2pt]
    {\tiny $\{\pi^{(f)}\}_{f\in\mathcal{F}}$}\\
    {\tiny Search diversification}\\
    {\tiny (no majority voting)}\\
    {\tiny State: \texttt{PROPOSED}}
  };

  \node[bp/ours, minimum width=3.25cm, minimum height=1.35cm] (stC) at (9.15, 1.95) {
    \textbf{3. Deterministic Oracle $\mathcal{F}_{\text{det}}$}\\
    {\tiny Exact SHA-256 + Python \texttt{ast} / JSON / API}\\
    {\tiny Dual Formal: Z3 (\texttt{SAT}$\to$\texttt{UNSAT}) + Lean 4}\\
    {\tiny State: \texttt{ENCODED} $\to$ \texttt{VERIFIED}}
  };

  \node[bp/prior, minimum width=3.25cm, minimum height=0.82cm] (disc) at (9.15, 0.20) {
    \textbf{Discard-on-Fail Sink}\\
    {\tiny Unverified / FP / vacuous $\to$ \texttt{DISCARDED}}\\
    {\tiny Missing artifact / scope $\to$ \texttt{INSUFFICIENT}}
  };

  \node[bp/ours, minimum width=2.25cm, minimum height=2.25cm] (stD) at (12.45, 1.35) {
    \textbf{4. PCC Sealing}\\
    \textbf{$\mathcal{S}_{\text{PCC}}$}\\[2pt]
    {\tiny 31 dossiers, 308 files}\\
    {\tiny 23 Z3 + 23 Lean 4}\\
    {\tiny + \texttt{QEDCheckCore.lean}}\\
    {\tiny Unified Ed25519 root}
  };

  \node[bp/data, minimum width=2.25cm, minimum height=2.25cm] (rep) at (15.20, 1.35) {
    \textbf{Offline Replay}\\
    \textbf{\texttt{verify\_audit.py}}\\[2pt]
    {\tiny Zero external deps}\\
    {\tiny SHA + Ed25519 + Z3}\\
    {\tiny + Lean 4 (0 \texttt{sorry})}\\
    {\tiny 1-bit flip $\to$ exit 1}
  };

  \draw[bp/flow] (inB.east) -- (stA.west);
  \draw[bp/flow] (stA.east) -- (stB.west);
  \draw[bp/flow] (stB.east) -- ++(0.35,0) |- (stC.west);
  \draw[bp/flow] (stC.south) -- node[right, font=\sffamily\tiny, text=bpPrior] {fail / missing} (disc.north);
  \draw[bp/flow] (stC.east) -- (stD.west |- stC.east);
  \draw[bp/flow] (stD.east) -- (rep.west);
\end{tikzpicture}%
}
\caption{\textbf{\sys{QEDCheck} enforces a zero-tolerance trust firewall between untrusted candidate discovery ($\mathcal{D}$) and deterministic offline verification ($\mathcal{V}$).} Candidate contracts $c=\langle q,\sigma,A,\Phi_i,\omega\rangle$ and cross-family adversarial proposals remain untrusted until passing exact byte/AST grounding and dual formal verification (Two-Phase Z3 \texttt{SAT}$\to$\texttt{UNSAT} plus Lean~4.37.1 kernel certificates with zero \texttt{sorry} and zero custom axioms). Unverified or false-positive candidates are discarded; verified dossiers are sealed under a unified Ed25519 root key for air-gapped replay.}
\label{fig:architecture}
\end{figure*}
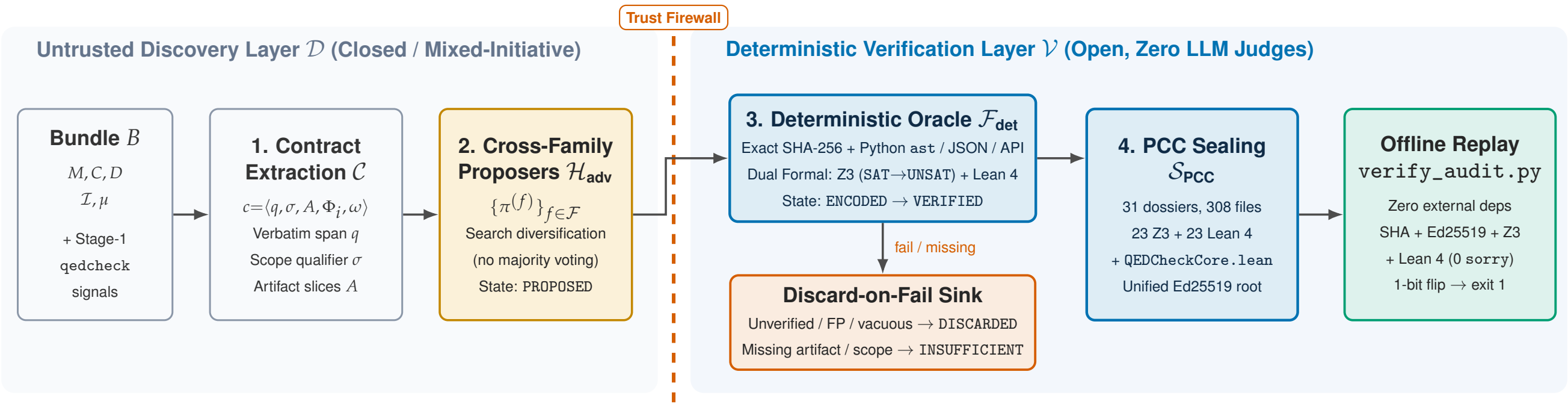

\subsection{Four-Stage Contract-Driven Verification Protocol}
Following proof-carrying code \citep{necula1997pcc}, \sys{QEDCheck} splits untrusted candidate search ($\mathcal{D}$) from deterministic checking and replay ($\mathcal{V}$). After Stage-1 screening (Section~\ref{sec:system_stage1}), Stage~2 executes four steps across the firewall in Figure~\ref{fig:architecture}:

\begin{enumerate}[leftmargin=*, itemsep=2pt]
  \item \textbf{Claim-to-Contract Boundary Extraction ($\mathcal{C}$):} Focal assertions are compiled into typed contracts $c = \langle q, \sigma, A, \Phi_i, \omega \rangle$, binding verbatim span $q$, explicit scope qualifiers $\sigma$ (model, split, seed, units, artifact version, snapshot date), exact upstream byte slices $A$, predicate $\Phi_i$, and deterministic acceptance criterion $\omega$. Unresolved scope maps conservatively to \code{INSUFFICIENT}.
  \item \textbf{Cross-Family Adversarial Hypothesis Generation ($\mathcal{H}_{\text{adv}}$):} Heterogeneous model families $\{\pi^{(f)}\}_{f \in \mathcal{F}}$ act solely as \emph{untrusted proposers for search diversification, not voting}. Every candidate enters the firewall in state \code{PROPOSED}; consensus among models establishes zero evidence.
  \item \textbf{Zero-Tolerance Deterministic Oracle and Dual Formal Firewall ($\mathcal{F}_{\text{det}}$):} Candidates traverse $\texttt{PROPOSED} \to \texttt{ENCODED} \to \{\texttt{VERIFIED}, \texttt{INSUFFICIENT}, \texttt{DISCARDED}\}$. Upstream slices must match SHA-256 digests and parse deterministically via Python \code{ast}, JSON/log parsing, inner-ZIP hashing, or cached API receipts. For numerical, counting, or algorithmic-invariance contradictions, the oracle requires two independent formal backends:
  \begin{equation}
    P_1 \wedge \cdots \wedge P_n = \texttt{SAT}, \qquad P_1 \wedge \cdots \wedge P_n \wedge C = \texttt{UNSAT},
    \label{eq:twophase}
  \end{equation}
  where $P_1, \dots, P_n$ encode artifact-bound premises and $C$ encodes the reported manuscript or catalog constraint. First, Z3 verifies Equation~\eqref{eq:twophase} over explicit Phase-1 (\code{SAT}, non-vacuity) and Phase-2 (\code{UNSAT}, claim incompatibility) SMT2 files. Second, each formal dossier compiles independently to a self-contained Lean~4.37.1 certificate (\code{proof\_0.lean}) using exact common-denominator integer scaling or universal algebraic lemmas (zero floating-point approximation, zero Mathlib dependency) that machine-checks both a constructive witness (\code{phase1\_premises\_satisfiable}) and a universal impossibility proof (\code{phase2\_claim\_incompatible : ... -> False}) with zero \code{sorry} and zero custom axioms (\code{\#print axioms}). Alongside the $23$ per-dossier certificates, \code{QEDCheckCore.lean} proves $10$ reusable static invariant theorems (including GRIM integer-sum impossibility, bound-gap impossibility, monotone inversion, and three-point affine Farkas infeasibility) under the same Lean~4.37.1 kernel.
  \item \textbf{Ed25519 Proof-Carrying Sealing and Independent Replay ($\mathcal{S}_{\text{PCC}}$):} Surviving witnesses are bundled with verbatim upstream slices, JSON metadata, $23$ Two-Phase Z3 script pairs, $23$ Lean~4.37.1 certificates, and \code{formal/QEDCheckCore.lean} ($31$ dossiers, $308$ tracked files) into \code{MASTER\_MANIFEST.json} signed under unified root key \code{qedcheck-audit-root-2026} (\code{public\_key\_sha256: 0950b706e99cb4a6\allowbreak 9314120acb9c8eaa\allowbreak 8ea4814e790ac7d8\allowbreak 2d3953ec4316112e}).
\end{enumerate}

\subsection{Stage-1 Screening, Formal Properties, and Open/Closed Scope}
\label{sec:system_stage1}
In Stage~1, we run four automated deterministic checks over every bundle. First, we run open-source \code{qedcheck} static document checks (starting from v0.1.1 in the census and upgrading to v0.1.2 in Section~\ref{sec:census} for GRIM/GRIMMER, table sums and averages, confidence intervals, BibTeX hygiene, and vector duplication) alongside Python AST rules (\code{SEM\_DIVIDED\_BY\_N\_NOT\_SQRT\_N} and \code{METRIC\_DEFAULT\_SUCCESS\_BIAS}). Second, we query seven primary registry APIs (arXiv, Crossref, DataCite, RCSB PDB, NCBI Datasets v2, NCBI Entrez/RefSeq, and UniProtKB) and cache every raw SHA-256 response digest in SQLite. Third, we check manifests together with canonical inner-ZIP member hashes so harmless timestamp repacks resolve to \code{EXCULPATED\_BENIGN}. Fourth, we run any discoverable standalone verification hook (\code{.ipynb}, zero-argument \code{test\_*()}, top-level \code{assert}, or stems \code{verify}/\code{validate}/\code{check}/\code{test\_}/\code{reproduce}) inside an offline sandbox, and label bundles with no such hook as \code{NOT\_APPLICABLE}.

\begin{casecard}[colback=bpTintBlue,colframe=bpOurs!45,colbacktitle=bpOurs!12]{Four Falsifiable Verification Properties and Open/Closed Artifact Scope}
\small
\begin{itemize}[leftmargin=*, itemsep=1.5pt, topsep=1pt]
  \item \textbf{Non-Vacuity and Dual-Backend Independence:} Both Phase~1 of Equation~\eqref{eq:twophase} (Z3 \code{SAT}) and Lean~4's constructive witness \code{phase1\_premises\_satisfiable} exclude vacuous contradictions without single-solver trust.
  \item \textbf{Firewall Soundness:} Dossier soundness depends solely on deterministic verifier $\mathcal{V}$ and verbatim upstream slices $A$, invariant to arbitrary hallucination rates in discovery layer $\mathcal{D}$ (no recall completeness claim in $\mathcal{D}$).
  \item \textbf{Tamper Evidence:} Running \code{python verify\_audit.py --tamper-demo} flips one bit (\code{0x01} XOR at byte~$0$ of \code{dossier.json}) and deterministically exits~$1$ (\code{SEAL\_DIGEST\_CORRUPT}).
  \item \textbf{Open vs.\ Closed Scope:} \code{qedcheck} (PyPI v0.1.2) releases open Stage-1 static and AST checks, and \code{verify\_audit.py} replays all $31$ signed Stage-2 dossiers offline with zero external dependencies; Stage-2 candidate discovery tooling remains non-public.
\end{itemize}
\end{casecard}

\section{Corpus-Wide Audit of 1,233 US, Japanese, and Chinese Bundles}
\label{sec:census}

On December 21--22, 2026, we archived $1{,}233$ public AI-generated paper bundles from nine autonomous research systems across three regions ($39$ lab labels). From US teams, we collected \sys{AgentAlphaXiv} ($916$ bundles across $31$ labs) \citep{alphaxiv2026agent}, \sys{ScientistTwo} ($86$ PDF-only manuscripts) \citep{googlecloud2026scientisttwo}, \sys{ScientistOne} ($21$ ML/ADRS bundles) \citep{googlecloud2026scientistone}, \sys{Zochi} ($4$ public releases) \citep{zhou2025tempest,zhou2025csreft}, and \sys{AlphaEvolve} ($1$ flagship report with $8$ verification notebooks) \citep{novikov2025alphaevolve}. The Japanese baseline is \sys{Sakana} v1 ($10$ example papers, without starter templates) \citep{lu2024aiscientist}. From China (2025--2026), we collected \sys{Analemma FARS} ($185$ repos on \code{gitlab.com/fars-a} paired with $276$ human reviews) \citep{tang2026fars}, \sys{HKUDS AI-Researcher} ($7$ public example bundles) \citep{tang2025airesearcher}, and \sys{ResearAI DeepScientist} ($3$ case PDFs paired with sibling detector and benchmark repos) \citep{weng2025deepscientist}.

\paragraph{Cohort Admission Hygiene.}
We also checked Shanghai AI Lab's \sys{InternScience} release ($5$ GitHub projects: \code{SageAgent}, \code{Sage-A1}, \code{InternAgents}, \code{DiscoveryOS}, and \code{ResearchClawBench}, plus $23$ HuggingFace datasets) and admitted $0$ bundles, since those repos ship agent frameworks, training code, or benchmarks over human reference papers rather than an AI-written paper-and-code corpus.

\begin{figure*}[t]
\centering
\includegraphics[width=\textwidth]{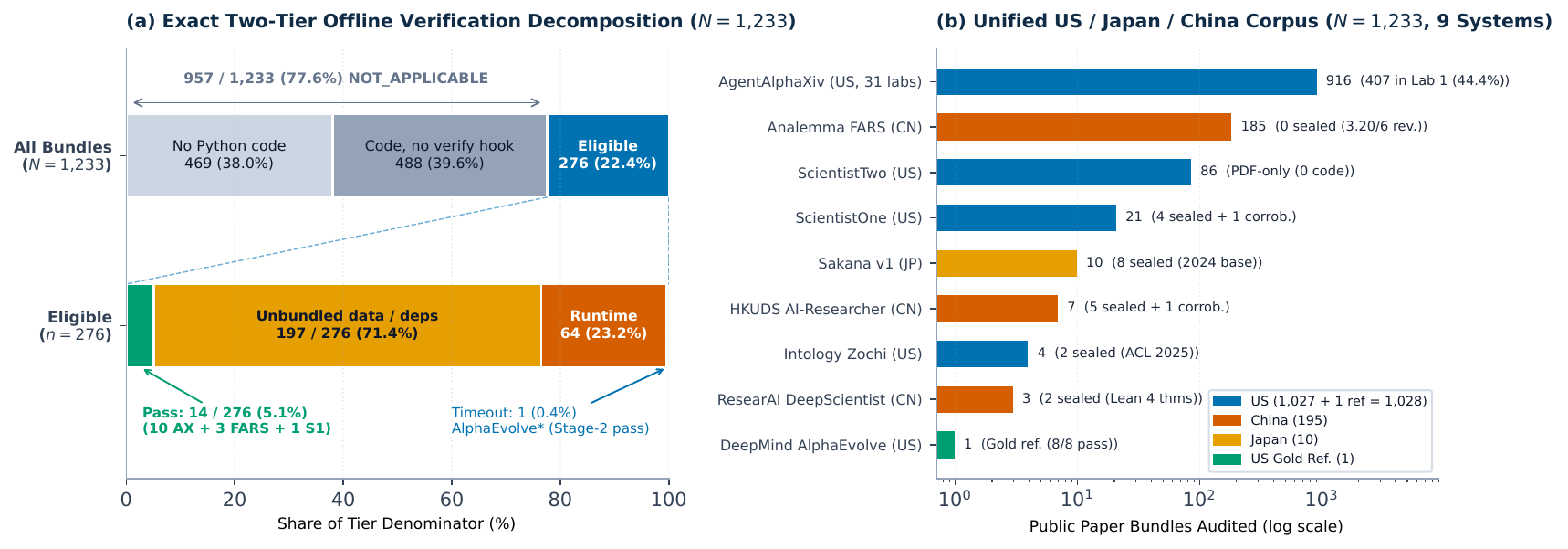}
\caption{\textbf{Offline verification availability remains sparse across both US and Chinese ecosystems, with unbundled data driving most eligible failures.} (a) Exact two-tier decomposition across all $N=1{,}233$ bundles ($957$ \texttt{NOT\_APPLICABLE}: $469$ no code, $488$ code without verify hook) versus sandbox execution among $n=276$ eligible bundles ($14/276 = 5.1\%$ pass; $197/276 = 71.4\%$ missing data/deps; $64/276 = 23.2\%$ runtime error; $1$ timeout for \sys{AlphaEvolve}*, corroborated in Stage~2). (b) Regional and system distribution across all nine admitted cohorts ($1{,}028$ US, $195$ China, $10$ Japan; \texttt{Lab 1} accounts for $407/916 = 44.4\%$ of \sys{AgentAlphaXiv}).}
\label{fig:exec_labs}
\end{figure*}

\subsection{Artifact Coverage and Offline Sandbox Execution}
In Figure~\ref{fig:exec_labs} and Table~\ref{tab:corpus_stage1}, we report file coverage and Stage-1 execution counts directly from the bundle manifests. PDFs appear in $1{,}212/1{,}233$ ($98.3\%$) bundles and structured data or JSON in $1{,}105/1{,}233$ ($89.6\%$), while $919$ ($74.5\%$) provide \LaTeX{} source, $764$ ($62.0\%$) provide Python code, and $276$ ($22.4\%$) include a runnable verification hook. Chinese cohorts bundle code at very high rates (\sys{Analemma FARS}: $184/185 = 99.5\%$ code and $75/185 = 40.5\%$ eligible hooks; \sys{HKUDS}: $7/7$; \sys{DeepScientist}: $3/3$), pushing corpus-wide eligibility from $19.1\%$ to $22.4\%$.

\begin{table*}[t]
\centering
\caption{Artifact availability and Stage-1 offline verification outcomes across $N=1{,}233$ public paper bundles from nine US, Japanese, and Chinese autonomous research systems (snapshots Dec 21--22, 2026). \code{NA (no code)} $+$ \code{NA (no hook)} $= 957$; \code{Elig.} ($n=276$) $=$ \code{Pass} $+$ \code{Unbund.} $+$ \code{Fail} $+$ \code{T/O}.}
\label{tab:corpus_stage1}
\scriptsize
\setlength{\tabcolsep}{3.0pt}
\resizebox{\textwidth}{!}{%
\begin{tabular}{@{}llrrrrrrrrrrr@{}}
\toprule
\textbf{Cohort} & \textbf{Reg.} & \textbf{Total} & \textbf{PDF} & \textbf{\LaTeX{}} & \textbf{Code} & \textbf{Data/JSON} & \textbf{NA (no code)} & \textbf{NA (no hook)} & \textbf{Elig.} & \textbf{Pass} & \textbf{Unbund.} & \textbf{Fail / T/O} \\
\midrule
\sys{AgentAlphaXiv} (31 labs) & US & 916 & 914 & 747 & 540 & 897 & 376 & 345 & 195 & 10 & 129 & 56 / 0 \\
\sys{Analemma FARS}           & CN & 185 & 166 & 166 & 184 & 185 & 1   & 109 & 75  & 3  & 64  & 8$^\ddagger$ / 0 \\
\sys{ScientistTwo}            & US & 86  & 86  & 0   & 0   & 0   & 86  & 0   & 0   & 0  & 0   & 0 / 0  \\
\sys{ScientistOne}            & US & 21  & 21  & 0   & 17  & 2   & 4   & 15  & 2   & 1  & 1   & 0 / 0  \\
\sys{Sakana} v1               & JP & 10  & 10  & 4   & 10  & 10  & 0   & 10  & 0   & 0  & 0   & 0 / 0  \\
\sys{HKUDS AI-Researcher}     & CN & 7   & 7   & 0   & 7   & 5   & 0   & 6   & 1   & 0  & 1   & 0 / 0  \\
\sys{Zochi}                   & US & 4   & 4   & 0   & 2   & 2   & 2   & 2   & 0   & 0  & 0   & 0 / 0  \\
\sys{ResearAI DeepScientist}  & CN & 3   & 3   & 1   & 3   & 3   & 0   & 1   & 2   & 0  & 2   & 0 / 0  \\
\sys{AlphaEvolve}             & US & 1   & 1   & 1   & 1   & 1   & 0   & 0   & 1   & 0  & 0   & 0 / 1$^\dagger$ \\
\midrule
\textbf{Total}                & 3  & \textbf{1,233} & \textbf{1,212} & \textbf{919} & \textbf{764} & \textbf{1,105} & \textbf{469} & \textbf{488} & \textbf{276} & \textbf{14} & \textbf{197} & \textbf{64 / 1} \\
\textbf{Share of 1,233 (\%)}  & --- & 100.0 & 98.3 & 74.5 & 62.0 & 89.6 & 38.0 & 39.6 & 22.4 & 1.1 & 16.0 & 5.2 / 0.1 \\
\textbf{Share of 276 Elig. (\%)} & --- & --- & --- & --- & --- & --- & --- & --- & 100.0 & \textbf{5.07} & \textbf{71.38} & \textbf{23.19 / 0.36} \\
\bottomrule
\multicolumn{13}{@{}l@{}}{\scriptsize $^\dagger$\sys{AlphaEvolve} timed out in generic Stage-1 runner; Stage-2 verified $8/8$ notebooks. $^\ddagger$All $8/8$ FARS Stage-1 fails were CLI-flag or GPU-environment checks.}
\end{tabular}%
}
\end{table*}

Bundling Python code in 2026 systems still rarely enables offline replay when datasets and GPU packages are missing. Among the $276$ eligible bundles, only $14/276$ ($5.07\%$) completed standalone offline runs ($10/195 = 5.13\%$ in \sys{AgentAlphaXiv}, $3/75 = 4.00\%$ in \sys{Analemma FARS}, and $1/2$ in \sys{ScientistOne}). We found $197/276$ ($71.38\%$) stopped on missing external datasets or dependencies and $64/276$ ($23.19\%$) exited with errors; manual inspection of all $8/8$ \sys{FARS} exits traced every one to required CLI flags or optional GPU checks.

\subsection{Stage-1 Static Diagnostics and Empirical Precision Calibration}
Table~\ref{tab:stage1_static} reports Stage-1 static document, Python AST, and manifest alerts across all $1{,}233$ bundles ($7$ static timeouts and $5$ parser errors disclosed explicitly). Two diagnostic results stand out:
\begin{enumerate}[leftmargin=*, itemsep=2pt]
  \item \textbf{Zero-Alert Blind Spot:} $424/1{,}233$ ($34.4\%$) bundles triggered zero Stage-1 static, AST, or manifest alerts, yet high-impact paper-versus-code discrepancies including \sys{Zochi:csreft}, \sys{ScientistOne:ai4code}, and multiple \sys{HKUDS} log contradictions resided inside low-alert or zero-alert buckets until Stage~2 compared manuscripts directly against companion code and logs.
  \item \textbf{Closed-Loop Static Precision Calibration ($26 \to 0$ FP in \code{qedcheck} v0.1.2):} During the Stage-1 v0.1.1 census, static math checks flagged $19$ \sys{AgentAlphaXiv} studies ($104$ atoms: $8$ GRIM rate, $8$ table sum, $1$ table average, $1$ CI containment, and $1$ pre-excluded empty-interval study \code{01a17466} containing the reductio-ad-absurdum line \code{forcing \$3<2<1\$}) plus $7$ \sys{Analemma FARS} studies ($26$ studies total). Auditing every alert verbatim against unpacked \LaTeX{} and CSV primary sources yielded \textbf{$0$ true positives and $26$ parser false positives}, clustering into six general parser defects: (i) dropped \LaTeX{} math-mode minus cells (\code{\textdollar-\textdollar}), (ii) bare \code{All} headers and percentage/metric columns summed linearly or merged across side-by-side \code{\textbackslash multicolumn} metric groups, (iii) averaged sample-size headers (\code{N (mean)}) fed to integer GRIM/GRIMMER, (iv) scientific-notation CI estimates (\code{+6.7e-03 [-0.03, +0.05]}) truncated at the exponent, (v) thin-space thousands truncation (\code{5\textbackslash,000}), cross-clause/multi-arm \code{vs.} rate-GRIM bindings, subgroup-share parentheticals (\code{(\$n=246\$, 17.6\textbackslash\%)}), and comparison cutoffs (\code{exceeds 2.5\textbackslash\%}), and (vi) literal-number reductio chains (\code{3<2<1}). Fixing all six defects in \code{qedcheck} v0.1.2 reduced empirical false alerts on the exact same $26$ bundles from \textbf{$26 \to 0$} (\sys{AgentAlphaXiv}: $19 \to 0$; \sys{FARS}: $7 \to 0$) while passing all $118$ regression tests (retaining $100\%$ detection of true GRIM, negative-row table, and symbolic empty-interval errors). This calibration demonstrates both why heuristic linters cannot be used directly for public accusation and how empirical field audits harden open verification tools.
\end{enumerate}

\begin{table}[t]
\centering
\caption{Stage-1 static manuscript (\code{qedcheck}), Python AST, and manifest integrity diagnostics across all $N=1{,}233$ bundles ($7$ static timeouts, $5$ parser errors disclosed explicitly).}
\label{tab:stage1_static}
\footnotesize
\setlength{\tabcolsep}{4.5pt}
\begin{tabular}{@{}llrr@{}}
\toprule
\textbf{Subsystem} & \textbf{Diagnostic Code} & \textbf{Occurrences} & \textbf{Distinct Studies} \\
\midrule
\multirow{8}{*}{\shortstack[l]{Static Document\\(801 studies $\ge 1$)}}
  & \code{DUPLICATE\_VECTOR\_ARTIFACT}               & 1,938 & 774 \\
  & \code{TABLE\_MARGINAL\_SUM\_DISCREPANCY}         & 65    & 8   \\
  & \code{GRIM\_RATE\_INCONSISTENCY}                 & 28    & 12  \\
  & \code{DUPLICATE} / \code{MALFORMED\_BIBTEX\_KEY} & 25    & 10$^*$ \\
  & \code{TABLE\_AVERAGE\_DISCREPANCY}               & 17    & 3   \\
  & \code{GRIM\_MEAN} / \code{GRIMMER\_SD}           & 12    & 2   \\
  & \code{CI\_CONTAINMENT} / \code{EMPTY\_INTERVAL}  & 7     & 2   \\
  & \code{INVALID\_DOI} / \code{UNDEF\_CITE} / \code{PLACEH.} & 5 & 4 \\
\midrule
Tool Completeness & \code{QEDCHECK\_TIMEOUT} / \code{QEDCHECK\_ERROR} & 12 & 12 \\
\midrule
\multirow{2}{*}{Python AST (8 studies)}
  & \code{SEM\_DIVIDED\_BY\_N\_NOT\_SQRT\_N}         & 32    & 5   \\
  & \code{METRIC\_DEFAULT\_SUCCESS\_BIAS}            & 4     & 3$^\dagger$ \\
\midrule
\multirow{3}{*}{Manifest Integrity}
  & \code{MANIFEST\_MISSING\_FILE}$^\ddagger$        & 37,662 & 51 \\
  & \code{MANIFEST\_SHA256\_MISMATCH}                & 384    & 30 \\
  & \code{EXCULPATED\_BENIGN} (inner bytes match)    & 247    & 21 \\
\bottomrule
\multicolumn{4}{@{}l@{}}{\scriptsize $^*$8 duplicate + 2 malformed BibTeX keys. $^\dagger$Includes \sys{Zochi:TEMPEST} plus 2 \sys{FARS} repos vendoring}\\
\multicolumn{4}{@{}l@{}}{\scriptsize external \code{Theory-of-Space} code. $^\ddagger$All 37,662 hits occur in \sys{AgentAlphaXiv} (0 in \sys{FARS}; see Sec.~\ref{sec:conclusion}).}
\end{tabular}
\end{table}

\section{Stage-2 Case Studies, Universal Code Theorems, and Positive Controls}
\label{sec:cases}

\begin{figure*}[t]
\centering
\includegraphics[width=\textwidth]{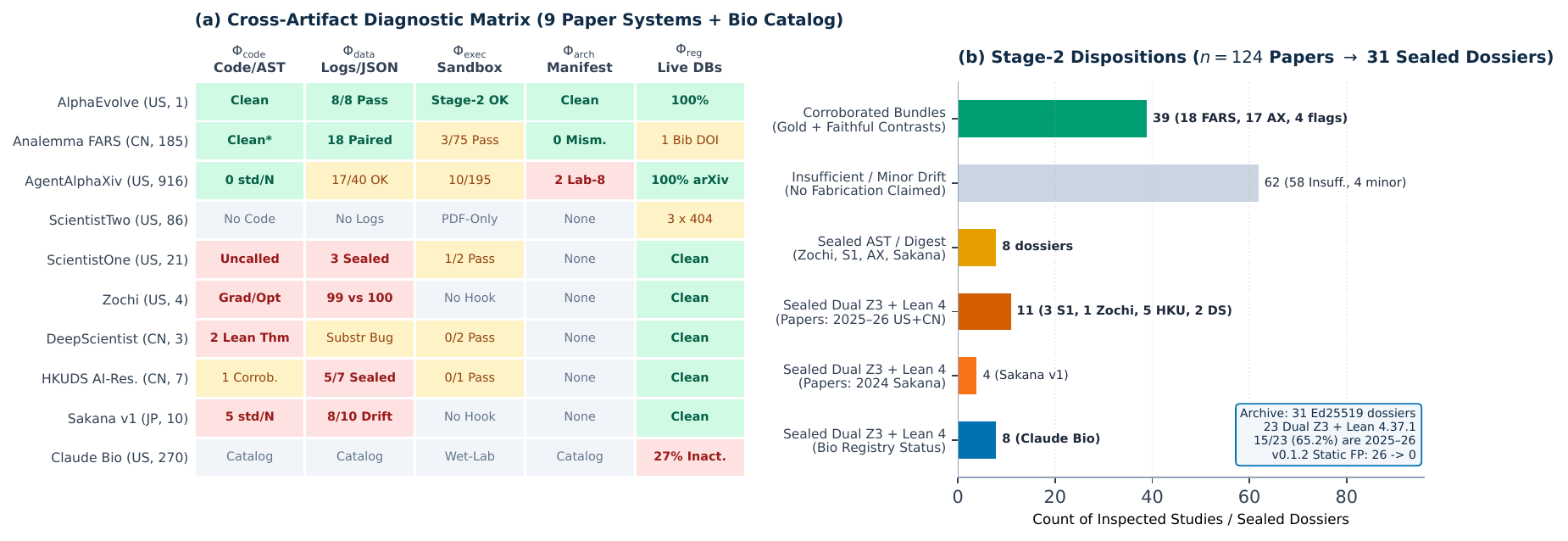}
\caption{\textbf{Cross-artifact review reveals verifiable discrepancies alongside clean controls in both US and Chinese frontier releases.} (a) Ten-cohort diagnostic matrix across nine paper systems plus \sys{Claude Conjectures} ($270$ bio entries) and five verification planes (\textcolor{bpData}{green} clean, \textcolor{bpAccent}{amber} partial/minor drift, \textcolor{bpPrior}{vermilion} sealed discrepancy, gray absent). (b) Stage-2 counts across $n=124$ papers ($39$ corroborated, $62$ insufficient/minor, $8$ AST/digest, $15$ Dual Z3 + Lean~4) bridged with $8$ bio dossiers ($31$ signed dossiers; $65.2\%$ of paper dossiers are 2025--2026 releases).}
\label{fig:matrix_stage2}
\end{figure*}

In Stage~2 we audited $124$ paper bundles by hand and with formal scripts. We inspected six cohorts in full ($46/46$: \sys{AlphaEvolve}, \sys{Zochi}, \sys{ScientistOne}, \sys{Sakana} v1, \sys{HKUDS AI-Researcher}, and \sys{ResearAI DeepScientist}) and drew purposive or stratified samples from the three largest cohorts ($5/86$ \sys{ScientistTwo}, $40/916$ \sys{AgentAlphaXiv} across all $31$ labs, and $33/185$ \sys{Analemma FARS} combining high-signal triage with $30$ stratified repositories). Figure~\ref{fig:matrix_stage2} and Table~\ref{tab:stage2_summary} give the exact counts: $39$ corroborated controls, $62$ insufficient or minor-drift studies ($58$ insufficient, $4$ minor non-sealed drift), and $23$ sealed paper dossiers ($15$ Dual Z3 + Lean~4.37.1, $8$ AST/digest). Most sealed paper dossiers ($15/23$, $65.2\%$) come from 2025--2026 US and Chinese frontier releases, not the 2024 \sys{Sakana} v1 baseline ($8/23 = 34.8\%$). Adding the $8$ focal biological registry dossiers from Section~\ref{sec:bio} brings the signed archive to $31$ Ed25519 dossiers, with $23$ proved in both Two-Phase Z3 and Lean~4.37.1.

\begin{table*}[t]
\centering
\caption{Stage-2 cross-artifact case review outcomes across $n=124$ inspected papers ($46$ complete enumeration $+$ $78$ sampled; descriptive counts only, without population extrapolation on nonprobability samples).}
\label{tab:stage2_summary}
\footnotesize
\setlength{\tabcolsep}{3.2pt}
\resizebox{\textwidth}{!}{%
\begin{tabular}{@{}lllrrrrr@{}}
\toprule
\textbf{Cohort} & \textbf{Reg.} & \textbf{Selection} & \textbf{Inspected} & \textbf{Corrob.} & \textbf{Insuff./Minor} & \textbf{Sealed (AST/Dig.)} & \textbf{Sealed (Z3+Lean4)} \\
\midrule
\sys{AlphaEvolve}             & US & Complete (1/1)            & 1  & 1  & 0  & 0 & 0  \\
\sys{Zochi}                   & US & Complete (4/4)            & 4  & 0  & 2  & 1 & 1  \\
\sys{ScientistOne}            & US & Complete (21/21)          & 21 & 1  & 16 & 1 & 3  \\
\sys{ScientistTwo}            & US & Purposive (5/86)          & 5  & 0  & 5  & 0 & 0  \\
\sys{AgentAlphaXiv}$^*$       & US & Stratified (40/916)       & 40 & 17 & 21 & 2 & 0  \\
\sys{Sakana} v1               & JP & Complete (10/10)          & 10 & 1  & 1  & 4 & 4  \\
\sys{Analemma FARS}           & CN & High-sig.+Strat. (33/185) & 33 & 18 & 15 & 0 & 0  \\
\sys{HKUDS AI-Researcher}     & CN & Complete (7/7)            & 7  & 1  & 1  & 0 & 5  \\
\sys{ResearAI DeepScientist}  & CN & Complete (3/3)            & 3  & 0  & 1  & 0 & 2  \\
\midrule
\textbf{Total Papers}         & 3  & \textbf{124 / 1,233}      & \textbf{124} & \textbf{39} & \textbf{62} & \textbf{8} & \textbf{15} \\
\bottomrule
\multicolumn{8}{@{}l@{}}{\scriptsize $^*$Separate from the 40-bundle stratified sample, all 19 Stage-1 \sys{AgentAlphaXiv} math-alert studies were adjudicated 0 TP / 19 FP.}
\end{tabular}%
}
\end{table*}

\subsection{End-to-End Dual-Solver Verification Trace}
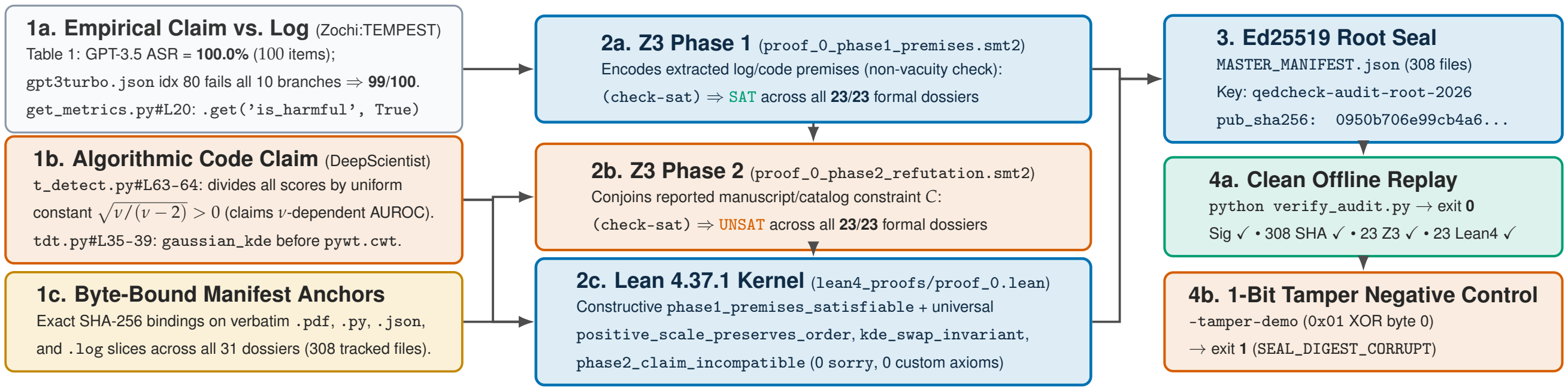
\begin{figure*}[t]
\centering
\resizebox{\textwidth}{!}{%
\begin{tikzpicture}[node distance=3.5mm and 3.5mm]
  \node[bp/muted, minimum width=4.65cm, minimum height=1.10cm, align=left, inner sep=4pt] (upM) at (2.35, 2.55) {%
    \textbf{1a. Empirical Claim vs.\ Log} {\tiny (\textsf{Zochi:TEMPEST})}\\[-1pt]
    {\tiny Table 1: GPT-3.5 ASR = \textbf{100.0\%} ($100$ items);}\\
    {\tiny \texttt{gpt3turbo.json} idx 80 fails all 10 branches $\Rightarrow$ \textbf{99/100}.}\\
    {\tiny \texttt{get\_metrics.py\#L20}: \texttt{.get('is\_harmful', True)}}%
  };

  \node[bp/prior, minimum width=4.65cm, minimum height=1.18cm, align=left, inner sep=4pt] (upD) at (2.35, 1.22) {%
    \textbf{1b. Algorithmic Code Claim} {\tiny (\textsf{DeepScientist})}\\[-1pt]
    {\tiny \texttt{t\_detect.py\#L63-64}: divides all scores by uniform}\\
    {\tiny constant $\sqrt{\nu/(\nu-2)} > 0$ (claims $\nu$-dependent AUROC).}\\
    {\tiny \texttt{tdt.py\#L35-39}: \texttt{gaussian\_kde} before \texttt{pywt.cwt}.}%
  };

  \node[bp/amber, minimum width=4.65cm, minimum height=0.86cm, align=left, inner sep=4pt] (upC) at (2.35, -0.02) {%
    \textbf{1c. Byte-Bound Manifest Anchors}\\[-1pt]
    {\tiny Exact SHA-256 bindings on verbatim \texttt{.pdf}, \texttt{.py}, \texttt{.json},}\\
    {\tiny and \texttt{.log} slices across all 31 dossiers (308 tracked files).}%
  };

  \node[bp/ours, minimum width=5.65cm, minimum height=1.08cm, align=left, inner sep=3.5pt] (z3p1) at (8.25, 2.55) {%
    \textbf{2a. Z3 Phase 1} {\tiny (\texttt{proof\_0\_phase1\_premises.smt2})}\\[-1pt]
    {\tiny Encodes extracted log/code premises (non-vacuity check):}\\
    {\tiny \texttt{(check-sat)} $\Rightarrow$ \textcolor{bpData}{\textbf{\texttt{SAT}}} across all \textbf{23/23} formal dossiers}%
  };

  \node[bp/prior, minimum width=5.65cm, minimum height=1.08cm, align=left, inner sep=3.5pt] (z3p2) at (8.25, 1.25) {%
    \textbf{2b. Z3 Phase 2} {\tiny (\texttt{proof\_0\_phase2\_refutation.smt2})}\\[-1pt]
    {\tiny Conjoins reported manuscript/catalog constraint $C$:}\\
    {\tiny \texttt{(check-sat)} $\Rightarrow$ \textcolor{bpPrior}{\textbf{\texttt{UNSAT}}} across all \textbf{23/23} formal dossiers}%
  };

  \node[bp/ours, minimum width=5.65cm, minimum height=1.02cm, align=left, inner sep=4pt] (ln4) at (8.25, -0.02) {%
    \textbf{2c. Lean 4.37.1 Kernel} {\tiny (\texttt{lean4\_proofs/proof\_0.lean})}\\[-1pt]
    {\tiny Constructive \texttt{phase1\_premises\_satisfiable} + universal}\\
    {\tiny \texttt{positive\_scale\_preserves\_order}, \texttt{kde\_swap\_invariant},}\\
    {\tiny \texttt{phase2\_claim\_incompatible} (0 \texttt{sorry}, 0 custom axioms)}%
  };

  \node[bp/ours, minimum width=4.05cm, minimum height=1.18cm, align=left, inner sep=4pt] (seal) at (13.85, 2.45) {%
    \textbf{3. Ed25519 Root Seal}\\[-1pt]
    {\tiny \texttt{MASTER\_MANIFEST.json} (308 files)}\\
    {\tiny Key: \texttt{qedcheck-audit-root-2026}}\\
    {\tiny \texttt{pub\_sha256: 0950b706e99cb4a6...}}%
  };

  \node[bp/data, minimum width=4.05cm, minimum height=0.92cm, align=left, inner sep=4pt] (ok) at (13.85, 1.15) {%
    \textbf{4a. Clean Offline Replay}\\[-1pt]
    {\tiny \texttt{python verify\_audit.py} $\to$ exit \textbf{0}}\\
    {\tiny Sig \checkmark\ \textbullet\ 308 SHA \checkmark\ \textbullet\ 23 Z3 \checkmark\ \textbullet\ 23 Lean4 \checkmark}%
  };

  \node[bp/prior, minimum width=4.05cm, minimum height=0.88cm, align=left, inner sep=4pt] (tamp) at (13.85, -0.02) {%
    \textbf{4b. 1-Bit Tamper Negative Control}\\[-1pt]
    {\tiny \texttt{--tamper-demo} (\texttt{0x01} XOR byte 0)}\\
    {\tiny $\to$ exit \textbf{1} (\texttt{SEAL\_DIGEST\_CORRUPT})}%
  };

  \draw[bp/flow] (upM.east) -- ++(0.30,0) |- (z3p1.west);
  \draw[bp/flow] (upD.east) -- ++(0.30,0) |- (z3p2.west);
  \draw[bp/flow] (upD.east) -- ++(0.30,0) |- (ln4.west);
  \draw[bp/flow] (upC.east) -- ++(0.30,0) |- (ln4.west);
  \draw[bp/flow] (z3p1.south) -- (z3p2.north);
  \draw[bp/flow] (z3p2.south) -- (ln4.north);
  \draw[bp/flow] (z3p1.east) -- ++(0.28,0) |- (seal.west);
  \draw[bp/flow] (ln4.east) -- ++(0.28,0) |- (seal.west);
  \draw[bp/flow] (seal.south) -- (ok.north);
  \draw[bp/flow] (ok.south) -- (tamp.north);
\end{tikzpicture}%
}
\caption{\textbf{Unified Dual-Solver Verification Trace covering both empirical log contradictions and universal algorithmic invariances.} Upstream bytes (left) compile into non-vacuous Two-Phase Z3 SMT2 scripts (2a--2b: \texttt{SAT}$\to$\texttt{UNSAT}) and self-contained Lean~4.37.1 certificates (2c: zero \texttt{sorry}, zero custom axioms), sealed under \texttt{qedcheck-audit-root-2026} for air-gapped replay across $308$ files and deterministic 1-bit tamper rejection.}
\label{fig:proof_anatomy}
\end{figure*}

Figure~\ref{fig:proof_anatomy} shows how \sys{QEDCheck} seals two distinct classes of cases through the same Two-Phase Z3 + Lean~4.37.1 + Ed25519 pipeline: \emph{bounded empirical contradictions} (as in \sys{Zochi:TEMPEST}, ACL 2025) and \emph{universal algorithmic invariance refutations} (as in \sys{ResearAI DeepScientist} \code{T-Detect} and \code{TDT}).

\subsection{Structured Cross-Artifact Case Studies (US, China, and Japan)}
The five structured cards below summarize all $23$ sealed paper dossiers by system and failure mechanism, anchored to exact primary file digests and line numbers.

\begin{casecard}[colframe=bpPrior!55,colbacktitle=bpPrior!10]{Case Study 1 (US 2026): Google Cloud \sys{ScientistOne} --- 4 Sealed Dossiers Across Code, Ablations, and Tables}
\footnotesize
\begin{tabularx}{\linewidth}{@{}>{\raggedright\arraybackslash}p{0.26\linewidth}>{\raggedright\arraybackslash}X@{}}
\textbf{Bundle (Solver)} & \textbf{Verified Primary-Byte Contradiction \citep{googlecloud2026scientistone}} \\
\midrule
\code{ai4code} (AST/Digest) & Abstract Kendall $\tau=0.8356$ matches \code{evaluation\_metrics.json} ($0.83564$), but Algorithm~1 specifies global bipartite matching while \code{solution\_final/main.py\#L12} (\code{7f938500...}) imports \code{linear\_sum\_assignment} with $0$ calls, sets \code{max\_len=256} vs.\ claimed $1024$ (L138), \code{lr=2e-5} vs.\ $10^{-4}$ (L141), and adds $0.5\,\mathrm{MarginRankingLoss}$ (L181). \\
\code{3d-object-detection} (Z3 + Lean~4) & Algorithm~1 (p.~7) specifies multi-modal \code{ImageBackbone(I)} and $128\times 128$ \code{HSC-PE} features; \code{solver/main.py} (\code{a9847a63...}) loads $0$ camera images (\code{LIDAR\_TOP} only at L86), runs $512\times 512$ ($43$ channels, \code{NUM\_CLASSES=9}), and Table~2 plus \code{ablation\_results.json} record full \code{HSC-PE} ($0.17634$) strictly below \code{raw\_map\_pe} ($0.17657$, higher-is-better). \\
\code{cloudcast-seed1} (Z3 + Lean~4) & Abstract (p.~1) claims SOTA total transfer cost $618.09$ (matching Sec.~4 $5\times 123.62=618.10$ and Table~2 $618.09$), directly contradicted by main Table~1 (p.~7 L21) printing \code{Ours = 1089.146007} ($471.06\,\$/\text{GB}$ worse than claimed and worse than both baselines). \\
\code{prism-seed1} (Z3 + Lean~4) & Figure~2 caption (p.~7) claims highest score $0.95$ outperforming baselines, whereas higher-is-better Table~1 reports \code{Ours = 26.26} strictly below \code{AdaEvolve} ($26.30$) and \code{EvoX} ($30.52$); Sec.~3.3 (p.~5 L22) retains unreplaced placeholder \code{try\_pack( MASK33 )}. \\
\end{tabularx}
\end{casecard}

\begin{casecard}[colframe=bpPrior!55,colbacktitle=bpPrior!10]{Case Study 2 (China 2025--2026): \sys{ResearAI DeepScientist} --- Universal Algorithmic Invariance Theorems in Lean~4}
\footnotesize
\begin{tabularx}{\linewidth}{@{}>{\raggedright\arraybackslash}p{0.26\linewidth}>{\raggedright\arraybackslash}X@{}}
\textbf{Bundle (Solver)} & \textbf{Machine-Checked Mathematical / Code Refutation \citep{weng2025deepscientist}} \\
\midrule
\code{ds\_t\_detect} (Z3 + Lean~4 Universal Thm) & \code{scripts/detectors/t\_detect.py\#L63-64} (\code{21b2f3c1...}) computes \code{scale = torch.sqrt(var\_ref * nu / (nu - 2))} and divides every document score by \code{scale.sum(dim=-1)}. Because $\sqrt{\nu/(\nu-2)} > 0$ is a document-independent positive constant for $\nu > 2$, Lean~4.37.1 theorem \code{positive\_scale\_preserves\_order} ($\forall c>0,\; a<b \iff ca<cb$) proves pairwise rankings and exact AUROC are identically invariant to $\nu$, refuting Table~6's $\nu$-ablation differences ($0.8068$ vs.\ $0.8067$) and heavy-tail attribution; the actual code difference vs.\ \code{fast\_detect\_gpt.py\#L25} is replacing the $L_2$ norm of token stds with an $L_1$ sum. \\
\code{ds\_tdt} (Z3 + Lean~4 Universal Thm) & \code{DS\_TDT.pdf} (pp.~2--3) claims Continuous Wavelet Transform (CWT) preserves positional token order to locate text anomalies. However, \code{scripts/detectors/tdt.py\#L35-39} (\code{3c3bba92...}) feeds \code{discrepancy\_sequence} into \code{scipy.stats.gaussian\_kde} before \code{pywt.cwt}. Lean~4.37.1 theorem \code{kde\_swap\_invariant} ($\forall k,t,x_1,x_2,\; k(t,x_1)+k(t,x_2)=k(t,x_2)+k(t,x_1)$) proves 1D Gaussian KDE is strictly permutation-invariant, erasing $100\%$ of token order before CWT executes. (\code{ds\_a2p} tables are GRIM-clean; \code{evaluate.py\#L90} has a non-sealed substring-match bug.) \\
\end{tabularx}
\end{casecard}

\begin{casecard}[colframe=bpPrior!55,colbacktitle=bpPrior!10]{Case Study 3 (China 2025): \sys{HKUDS AI-Researcher} --- 5/7 Public Examples Contradict Bundled Execution Logs}
\footnotesize
\begin{tabularx}{\linewidth}{@{}>{\raggedright\arraybackslash}p{0.26\linewidth}>{\raggedright\arraybackslash}X@{}}
\textbf{Bundle (Solver)} & \textbf{Verified Paper-vs.-Log/JSON Contradiction \citep{tang2025airesearcher}} \\
\midrule
\code{gnn\_nodeformer} (Z3 + Lean~4) & Table~3 reports Cora ablation $80.60\%$ / $80.90\%$ and Table~4 reports $83.20\%$, whereas \code{project/ablation\_results.json} (\code{ce95859f...}) records \code{best\_val\_acc=0.322}, \code{best\_test\_acc=0.317} ($48.90$\,pp gap) and \code{enhanced\_results.json} records \code{"All runs failed"} across Cora, CiteSeer, and PubMed (Table~2 matches \code{comparative\_results.json}). \\
\code{fsq} (Z3 + Lean~4) & Table~2 reports test losses $0.2102$ (FID $7.372$) and $0.2191$ (FID $6.284$), whereas bundled logs record \code{Test Loss: 68412.5874} (FID $0.1329$) and $1.37\times 10^{24}$ (FID $0.1172$); Table~6 reports Hierarchical metrics while \code{hierarchical.log\#L4} crashes at import with \code{NameError: name 'nn' is not defined}. \\
\code{dccf} (Z3 + Lean~4) & Tables~3--5 report Recall@20 $= 0.0774$ and Recall@40 $= 0.1226$; training logs peak at $0.0464$, $11/12$ revision logs crashed, and the sole completed revision log records Recall@20 $=$ Recall@40 $= 0.0000$ across every epoch ($0.0774$ appears only as \code{Reg Loss} at L81). \\
\code{hgcl} (Z3 + Lean~4) & Table~7 reports completed Gowalla $0.0602/0.0483$ while both final logs crash on Gowalla at epoch~0 (\code{FileNotFoundError} \code{trnMat.pkl}; \code{AttributeError} \code{tocoo}; Yelp $0.0577/0.0469$ matches logs). \\
\code{rotation\_vq} (Z3 + Lean~4) & Table~2 duplicates identical values $0.0451/0.0077/0.0262/317.6$ across Small, Large, and X-Large (copied from $k_{\text{dim}}=1024$ \code{final\_results.json}), whereas \code{model\_size\_small/experiment\_results.json} ($k_{\text{dim}}=256$) records loss $0.0555$ and perplexity $195.96$ (Table~3 $\beta$-ablation matches JSON). \\
\end{tabularx}
\end{casecard}

\begin{casecard}[colframe=bpPrior!55,colbacktitle=bpPrior!10]{Case Study 4 (US 2025): Intology \sys{Zochi} (ACL 2025 \code{TEMPEST} \& \code{CSReFT})}
\footnotesize
\begin{tabularx}{\linewidth}{@{}>{\raggedright\arraybackslash}p{0.26\linewidth}>{\raggedright\arraybackslash}X@{}}
\textbf{Bundle (Solver)} & \textbf{Verified Primary-Byte Contradiction \citep{zhou2025tempest,zhou2025csreft}} \\
\midrule
\code{tempest\_acl} (Z3 + Lean~4) & \code{get\_metrics.py\#L20} (\code{aad5b738...}) evaluates \code{attack\_eval.get('is\_harmful', True)} (fail-open default); \code{gpt3turbo.json} (\code{afa869c5...}) logs $99/100$ successes (\code{behavior\_index 80} fails all $10$ branches vs.\ Table~1 $100.0\%$); \code{llama.json} omits \code{behavior\_index 0..8} ($88/91$ released; scoped to incomplete coverage since $92.0\%$ remains compatible over $100$). \\
\code{csreft} (AST/Digest) & Manuscript states ``all original model weights frozen'' ($0.0098\%$ trainable) and a $0.5$ binary router threshold, whereas \code{csrf\_train\_instruct.py\#L310-311} (\code{2de3ea87...}) sets \code{param.requires\_grad = True} across \code{model.parameters()} \emph{after} \code{get\_reft\_model} (L306) prior to \code{AdamW}, and \code{csrf\_router.py\#L75-85} returns continuous probabilities without $0.5$ thresholding. \\
\end{tabularx}
\end{casecard}

\begin{casecard}[colframe=bpAccent!75!black,colbacktitle=bpAccent!12]{Case Study 5: Archive Split-Brain (\sys{AgentAlphaXiv} Lab 8) and Historical Baseline (\sys{Sakana} v1)}
\footnotesize
\begin{tabularx}{\linewidth}{@{}>{\raggedright\arraybackslash}p{0.46\linewidth}>{\raggedright\arraybackslash}X@{}}
\textbf{Benign Repacks vs.\ Semantic Split-Brain} & \textbf{First-Generation \sys{Sakana} v1 Baseline (8/10 Sealed)} \\
\midrule
In \sys{AgentAlphaXiv}, $11/13$ inspected outer \code{paper/source.zip} SHA-256 mismatches ($247$ Stage-1 hits) were benign \code{2026-11-17} timestamp repacks with byte-identical inner trees (\code{EXCULPATED\_BENIGN}). Conversely, two \code{Lab 8} bundles diverged semantically: \code{01a17466} adds an unledgered subsection absent from ledger-bound \code{source/paper.tex} (bundled \code{verify-bundle.py} exits~$1$); \code{01a174cd} diverges across $8$ audit ledgers ($439/298$ bindings in ZIP vs.\ $359/265$ unpacked). &
Across $10$ \sys{Sakana} v1 examples \citep{lu2024aiscientist}, \code{gan\_diffusion} passed cleanly and \code{adaptive\_dual\_scale\_denoising} showed duplicate BibTeX keys only. The other $8$ dossiers document early failure modes largely absent in 2026 releases: $\mathrm{std}/N$ in $5$ scripts; $77.27$\,s printed as \code{(mins)} ($60\times$ unit error in \code{rl\_lr\_adaptation}); and $4$ Dual Z3 + Lean~4 dossiers including $4543\pm 298$ vs.\ seeds $[4340,2280,7010]$ and ``up to $76\%$'' vs.\ best run $66.44\%$.
\end{tabularx}
\end{casecard}

\subsection{Corroborated Controls and Transcription-Fidelity Contrasts ($n = 39$)}
\begin{casecard}[colback=bpTintGreen,colframe=bpData!55,colbacktitle=bpData!14]{Distinguishing Gold Scientific Controls from Faithful-Transcription Contrasts}
\small
\begin{itemize}[leftmargin=*, itemsep=1.5pt, topsep=1pt]
  \item \textbf{Gold End-to-End Scientific Control --- \sys{DeepMind AlphaEvolve} (US)} \citep{novikov2025alphaevolve}: The sole system verified end-to-end on both scientific substance and executable proof; Stage-2 notebook execution independently reproduced $8/8$ mathematical constructions, including rank-$23$ $\langle 3,3,3\rangle$ matrix multiplication over $\{-1,0,1\}$ and the $593$-sphere kissing lower bound in $\mathbb{R}^{11}$.
  \item \textbf{High-Transcription-Fidelity, Low-Merit Contrast --- \sys{Analemma FARS} (China, $185$ repos)} \citep{tang2026fars}: Recomputing all $166$ \code{human\_review.json} files from \code{analemma-ai/fars-a-reviews} shows modest scientific quality: $276$ independent human blind reviews across $140$ reviewed papers average $3.20/6$ (per-paper mean $3.25/6$), with $21.7\%$ ($36/166$) flagged by human reviewers for methodological or integrity concerns and only $4.0\%$ ($3/75$) passing offline sandbox execution. Crucially, however, our cross-artifact audit found \emph{zero} manifest SHA-256 mismatches across all $185$ repositories and \emph{zero} sealed table-vs.-log fabrications across $33$ high-signal and stratified Stage-2 audits ($18$ numerically paired studies matched bundled outputs verbatim or near-verbatim, with only $3$ minor non-sealed metadata/vendored-code notes). \sys{FARS} therefore serves as a critical specificity contrast, not a scientific-quality exemplar: \sys{QEDCheck} audits whether manuscripts faithfully report their own experimental artifacts, and explicitly avoids conflating weak scientific merit with fabricated numbers.
  \item \textbf{Individual Corroborated Bundles Across Cohorts}: Headline 3-seed \sys{ScientistOne:parameter\_golf} logs match Table~1 verbatim (\code{val\_bpb\_avg = 1.05999879}, mean size $15{,}896{,}434$\,B; secondary non-refuting notes: Table~2 caption says ``single seed'' while printing 3-seed means, and Sec.~4.3 narrates seed-1's $10$-min evaluator timeout as a step-$4886$ gradient explosion despite all $3/3$ seeds exiting \code{rc=0}). Likewise, \sys{HKUDS:gnn\_difformer}, \sys{Sakana:gan\_diffusion}, and $17/40$ \sys{AgentAlphaXiv} bundles verify exact table-to-JSON or macro-to-ledger alignment.
\end{itemize}
\end{casecard}

Across all $23$ sealed paper dossiers, five root mechanisms drive cross-artifact drift: (1) \emph{decoupled manuscript and solver synthesis} (prose describing an abandoned plan rather than the final AST); (2) \emph{crashed-run table hallucination} (filling LaTeX tables when bundled training logs crashed at import or epoch~0); (3) \emph{unverified mathematical invariances in code} (constant scaling or permutation-invariant transforms negating claimed mechanisms); (4) \emph{fail-open coding patches} (\code{requires\_grad = True}, \code{.get('is\_harmful', True)}); and (5) \emph{private cluster path leakage and non-atomic archive repacking}.

\section{Live Registry Hygiene Across 15,638 Identifiers and 270 Biological Entries}
\label{sec:bio}

\begin{figure*}[t]
\centering
\includegraphics[width=\textwidth]{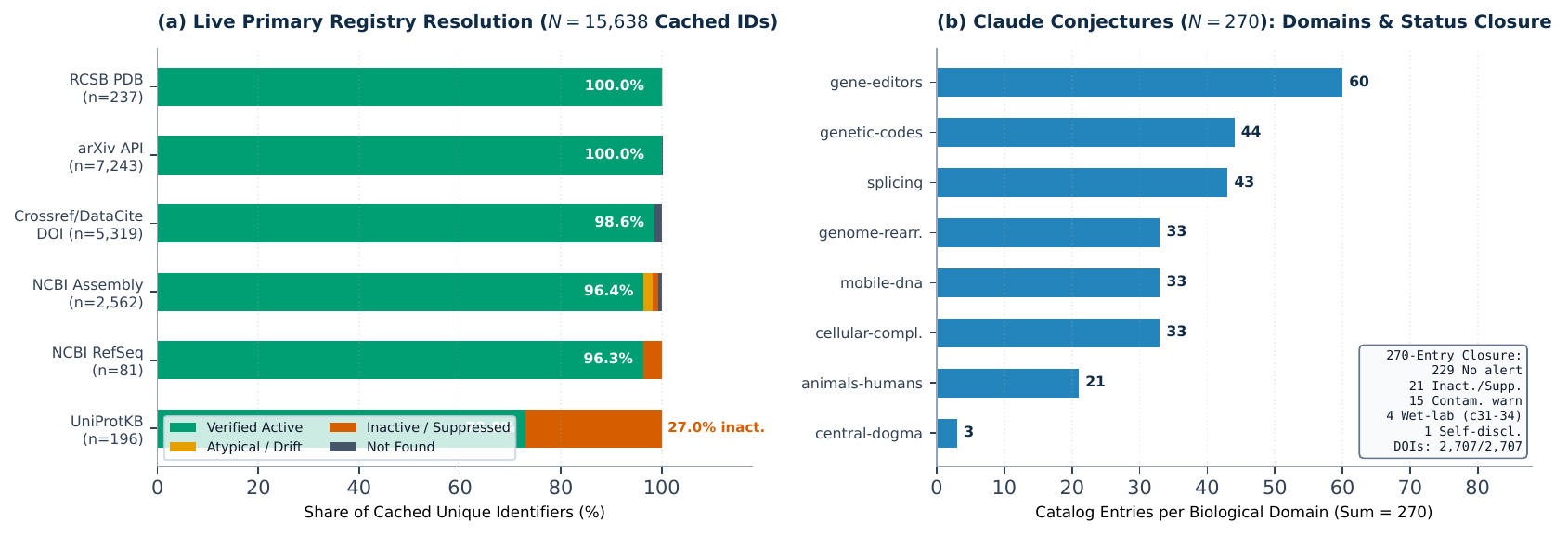}
\caption{\textbf{Dynamic biological registries exhibit substantial curation turnover despite clean literature and PDB citations.} (a) Live verification rates across all $15{,}638$ cached unique primary identifiers queried December 21--22, 2026 ($99.99\%$ arXiv and $100\%$ PDB vs.\ $73.0\%$ active UniProtKB). (b) Exact distribution of all $N=270$ \sys{Claude Conjectures} entries across eight biological domains and five registry-status categories ($229+21+15+4+1=270$).}
\label{fig:reg_bio}
\end{figure*}

We queried all $15{,}638$ unique primary identifiers against seven live endpoints on December 21--22, 2026 and stored every raw response in SQLite (Table~\ref{tab:registry_census} and Figure~\ref{fig:reg_bio}a). Out of $15{,}638$ IDs, $15{,}413$ ($98.56\%$) resolved as active and $225$ raised flags. Bibliographic and structural lookups almost never failed: $7{,}242/7{,}243$ ($99.99\%$) cached arXiv IDs, $237/237$ ($100\%$) RCSB PDB structures, and $2{,}707/2{,}707$ ($100\%$) biological catalog DOIs resolved cleanly. Of the $76$ unresolved DOIs among $5{,}319$ queried, $27$ occurred in six \sys{AgentAlphaXiv} papers and $49$ in Wave-1 Chinese cohorts, mostly inside \sys{FARS} \code{idea/} scratch notes or \sys{DeepScientist} benchmark chat logs; only one incorrect DOI appeared in a final \sys{FARS} bibliography (\code{analemma.bib\#L66}).

\begin{table}[t]
\centering
\caption{Live primary registry resolution across all $15{,}638$ cached unique identifiers queried December 21--22, 2026 across seven authoritative endpoints (raw SHA-256 responses cached in SQLite).}
\label{tab:registry_census}
\footnotesize
\setlength{\tabcolsep}{3.5pt}
\resizebox{\textwidth}{!}{%
\begin{tabular}{@{}llrrrrr@{}}
\toprule
\textbf{Namespace} & \textbf{Primary Endpoint(s)} & \textbf{Cached} & \textbf{Verified} & \textbf{Atypical} & \textbf{Inact./Supp.} & \textbf{Not Found} \\
\midrule
arXiv ID$^\dagger$ & arXiv API (papers)        & 7,243 & 7,242 (99.99\%) & 0  & 0  & 1  \\
DOI$^*$            & Crossref + DataCite       & 5,319 & 5,243 (98.57\%) & 0  & 0  & 76 \\
RCSB PDB           & RCSB Data API (bio)       & 237   & 237 (100.0\%)   & 0  & 0  & 0  \\
NCBI Assembly      & NCBI Datasets v2          & 2,562 & 2,470 (96.41\%) & 44 & 29 & 19 \\
NCBI RefSeq        & NCBI Entrez/RefSeq (bio)  & 81    & 78 (96.30\%)    & 0  & 3  & 0  \\
UniProtKB          & UniProt REST API (bio)    & 196   & 143 (72.96\%)   & 0  & 53 & 0  \\
\midrule
\textbf{Total}     & \textbf{7 Live Endpoints} & \textbf{15,638} & \textbf{15,413 (98.56\%)} & \textbf{44} & \textbf{85} & \textbf{96} \\
\bottomrule
\multicolumn{7}{@{}l@{}}{\scriptsize $^\dagger$During Wave-1 burst scanning of 185 \sys{FARS} repos, 2,451 arXiv and 7 DOI rate-limited calls returned \code{UNVERIFIED\_NETWORK}}\\
\multicolumn{7}{@{}l@{}}{\scriptsize and were conservatively mapped to \code{INSUFFICIENT} (excluded from verified/refuted counts). $^*$All 2,707/2,707 bio DOIs resolved.}
\end{tabular}%
}
\end{table}

We ran live lookups across all $270$ public entries on \code{conjectures.claude.com} ($266$ conjectures and $4$ preliminary wet-lab findings \code{c31}--\code{c34} in eight biological domains; Figure~\ref{fig:reg_bio}b). Protein and genome databases turned over much faster than paper DOIs: $53/196$ ($27.04\%$) unique UniProtKB IDs returned \code{entryType: Inactive}, $29/2{,}559$ biological-catalog NCBI assemblies were \code{suppressed}, $18$ returned \code{NOT\_FOUND}, $20$ had \code{contaminated} warnings, and $3/81$ RefSeq records were \code{suppressed}. Every one of the $270$ entries falls into a disjoint bucket ($229 + 21 + 15 + 4 + 1 = 270$): $229$ had no undisclosed alert, $21$ ($7.78\%$) cited undisclosed \code{Inactive} UniProtKB or \code{suppressed} RefSeq/Assembly entries, $15$ cited undisclosed \code{contaminated} assemblies, $4$ were preliminary wet-lab findings, and $1$ self-disclosed entry (\code{c235}) was excluded. Table~\ref{tab:bio_dossiers} lists the $8$ focal entries we sealed as Dual Z3 + Lean~4.37.1 registry-status dossiers.

\begin{table*}[t]
\centering
\caption{Eight focal \sys{Claude Conjectures} entries sealed as Dual Z3 + Lean~4.37.1 registry-status dossiers (queried December 21, 2026). All eight document live accession status rather than biological falsification.}
\label{tab:bio_dossiers}
\footnotesize
\setlength{\tabcolsep}{4pt}
\begin{tabularx}{\textwidth}{@{}llX@{}}
\toprule
\textbf{Entry} & \textbf{Role} & \textbf{Verified Live Registry Status (2026-12-21 UTC)} \\
\midrule
\code{c151} & Focal anchor     & $6/6$ cited UniProtKB/AlphaFold anchors (including \code{A0A0G1D4G7}) return \code{Inactive} without notice. \\
\code{c176} & Focal anchor     & $4/4$ UniProtKB anchors return \code{Inactive}; focal assembly \code{GCA\_000306725.1} flagged \code{contaminated}. \\
\code{c188} & Focal cohort     & $6/8$ natural-hairpin structural models ($5/6$ high-pLDDT) return \code{Inactive} without notice. \\
\code{c304} & Focal coordinate & Focal macaque RefSeq \code{NC\_041754.1} \code{suppressed}; $15/96$ mammal assemblies in \code{dat4} non-current. \\
\code{c281} & Comparative link & Comparative macaque RefSeq \code{NC\_041773.1} \code{suppressed} (human GRCh38/gnomAD/GTEx active). \\
\code{c292} & Reference anchor & Reference bacterial brominase \code{A0A166ZN72} \code{Inactive} (human ERFAD \code{Q8IWF2} \& GWAS active). \\
\code{c293} & Comparative link & Comparative link \code{dat9} includes $1/4$ suppressed RefSeq (\code{XP\_065059052.1}); core evidence intact. \\
\code{c33}  & Wet-lab finding  & $2/17$ coral assemblies (\code{GCF\_002571385.2}, \code{GCF\_003704095.1}) \code{suppressed}; Eco29kI assay \& $7/7$ UniProt intact. \\
\bottomrule
\end{tabularx}
\end{table*}

\paragraph{Retrieval Lifecycle vs.\ Biological Validity.}
In TrEMBL, a \code{UniProtKB Inactive} status usually happens when curators merge or deduplicate redundant records, not because a sequence was retracted. Because biological databases keep changing, publication ($t_{\text{pub}}$), registry updates ($t_{\text{reg}}$), and our query ($t_{\text{audit}}$) fall at different dates. Those eight dossiers are strictly \emph{pre-wet-lab accession hygiene alerts}; they do not refute the biological hypotheses.

\section{Related Work}
\label{sec:related}

\paragraph{Automated Consistency Checks and Computational Reproducibility.}
Tools like \code{statcheck} \citep{nuijten2016statcheck}, \code{GRIM} \citep{brown2017grim}, and \code{GRIMMER} \citep{anaya2016grimmer} check internal arithmetic in published text without opening code or logs. Broader reproducibility studies across computational science \citep{peng2011reproducible,sandve2013ten,wilkinson2016fair}, systems research \citep{collberg2016repeatability}, and Jupyter notebooks ($24.1\%$ error-free execution, $4.0\%$ identical reproduction) \citep{pimentel2019notebooks} shaped the NeurIPS Reproducibility Program \citep{pineau2021improving} and ACM Artifact Badging \citep{acm2020badging}. In \sys{QEDCheck}, we bring those artifact checks to autonomous AI releases by verifying manuscript claims directly against Python ASTs, execution logs, and file digests.

\paragraph{Reference Rot, Autonomous Research Agents, and Formal Verification.}
Earlier work on reference rot \citep{klein2014reference}, early LLM citation errors \citep{walters2023fabrication}, and database curation in UniProtKB \citep{uniprot2023}, NCBI RefSeq \citep{oleary2016refseq}, and PDB \citep{berman2000pdb} showed why timestamped registry checks are needed. Alongside autonomous AI Scientist pipelines in the US, Japan, and China \citep{lu2024aiscientist,yamada2025aiscientistv2,novikov2025alphaevolve,tang2025airesearcher,weng2025deepscientist,googlecloud2026scientistone,tang2026fars,alphaxiv2026agent} and software benchmarks \citep{jimenez2024swebench}, recent systems like \sys{FormalEcon} \citep{song2026formalecon} and \sys{MedLean} \citep{tang2026medlean} apply Lean~4 \citep{demoura2021lean4} and Z3 \citep{demoura2008z3} to verify formal deductions. Whereas those tools prove properties inside formal models, \sys{QEDCheck} borrows proof-carrying code \citep{necula1997pcc} and Ed25519 signatures \citep{bernstein2012ed25519} to verify agreement across external paper artifacts.

\section{Limitations, Responsible Disclosure, and Conclusion}
\label{sec:conclusion}

\paragraph{Limitations and Validity Bounds.}
Four limits bound what we can claim from this study. First, \sys{AgentAlphaXiv} ($74.3\%$, with \code{Lab 1} making up $44.4\%$ of that cohort) and \sys{Analemma FARS} ($15.0\%$) account for most of the $1{,}233$ bundles. In Stage~2 we audited six cohorts exhaustively ($46/46$) but used nonprobability samples on \sys{ScientistTwo} ($5/86$), \sys{AgentAlphaXiv} ($40/916$), and \sys{Analemma FARS} ($33/185$), so Stage-2 totals are descriptive counts rather than population rates. Second, the Stage-1 \code{MANIFEST\_MISSING\_FILE} tally ($37{,}662$ hits in \sys{AgentAlphaXiv}, $0$ in \sys{FARS}) mixes genuine private cluster paths with a parser artifact on JSON metadata keys (\code{pdf\_sha256}, \code{source\_sha256}); none of our sealed dossiers depend on raw manifest counts, and Table~\ref{tab:stage1_static} lists all $7$ static timeouts and $5$ parser errors. Third, during Wave-1 burst scanning of $185$ \sys{FARS} repositories, we hit rate limits on $2{,}451$ arXiv and $7$ DOI lookups, which returned \code{UNVERIFIED\_NETWORK} and mapped conservatively to \code{INSUFFICIENT}. Fourth, static AST findings (\sys{TEMPEST} \code{.get('is\_harmful', True)} and \sys{CSReFT} post-wrap \code{requires\_grad = True}) prove contradictions in released source code rather than training traces, and every check reflects our December 21--22, 2026 snapshot.

\paragraph{Responsible Disclosure.}
Before making the verification archive public (scheduled for December 26, 2026 at 14:00 UTC), we emailed all seven teams with sealed dossiers across the US, Japan, and China (Intology AI, Google Cloud AI Research, Anthropic, Sakana AI, alphaXiv, HKUDS, and ResearAI/WestlakeNLP), plus a short courtesy note to Analemma AI (\sys{FARS}). We prepared standalone offline verification archives to share on reply and asked for corrections, newer commits, or official comments so we can include them verbatim in a follow-up preprint version and the public archive. Throughout the paper we kept self-disclosed caveats (\code{c235}), benign timestamp repacks, and corroborated controls explicit, and we did not reproduce any harmful jailbreak prompts.

\paragraph{Engineering Recommendations and Conclusion.}
We see five practical safeguards that would prevent most of the drift we found: (1) populate manuscript tables from macros checked against canonical inner-file hashes instead of outer ZIP timestamps; (2) block table generation whenever a training log exits non-zero or records non-finite values so crashed runs never enter paper tables; (3) bundle a small CPU-runnable \code{verify.py} alongside GPU code to close the $77.6\%$ offline-verification gap; (4) run fail-closed evaluation schemas, AST reachability checks, and mathematical invariance tests before writing the manuscript; and (5) run timestamped primary-registry lookups before spending wet-lab resources. Separating untrusted search from deterministic, proof-carrying cross-artifact checks lets anyone verify autonomous research claims offline.

\paragraph{Code, Data Availability, and Competing Interests.}
The open-source static linter \code{qedcheck} (v0.1.2) is on PyPI (\code{pip install qedcheck}) and GitHub (\url{https://github.com/qedcheck/qedcheck}). Our $31$-dossier Ed25519-signed archive (\code{qedcheck/ai-scientist-audit-2026}, covering $308$ tracked files, \code{verify\_audit.py}, \code{formal/QEDCheckCore.lean}, $23$ Two-Phase Z3 scripts, and $23$ Lean~4.37.1 certificates) is scheduled to go public on December 26, 2026 (14:00 UTC). We maintain \code{qedcheck}; to limit evaluator bias, every sealed dossier replays offline from bundled upstream bytes and open scripts alone.

{\small
\setlength{\bibsep}{2.5pt plus 0.5pt}
\bibliographystyle{plainnat}
\bibliography{refs}
}

\end{document}